\documentclass[
  aps,
  pre,
  twocolumn,
  showpacs,
  superscriptaddress,
  longbibliography
]{revtex4-2} %

\usepackage{graphicx}
\usepackage{xcolor}
\usepackage{lineno}
\usepackage{times}
\usepackage{amsmath}
\usepackage{amssymb}
\usepackage{algpseudocode}   %
\usepackage{booktabs}
\usepackage{color}
\usepackage{natbib}
\usepackage{comment}
\usepackage{bm, mathrsfs}

\newcommand{\prior}[1]{}                %

\newcommand{\vc}[1]{\boldsymbol{#1}} %

\usepackage[utf8]{inputenc}
\usepackage[tight, sf]{subfigure}%

\newcommand{\dd}{\mathrm{d}}

\newcommand{\be}{\begin{eqnarray}}
\newcommand{\ee}{\end{eqnarray}}

\def\xp{\vc{x}_p}

\newcommand{\ds}{\dd s}

\usepackage{hyperref}
\hypersetup{colorlinks=true, citecolor=blue, urlcolor=blue, linkcolor=blue}

\usepackage{comment}

\begin{document}

\title{%
Path memory enhances diffusivity of wave-dressed active particles}

\author{Frane A. Ljubetic}
\affiliation{Department of Mathematics, University of North Carolina, Chapel Hill, NC 27599, USA}

\author{Austin M. Blitstein}
\affiliation{Department of Mathematics, University of North Carolina, Chapel Hill, NC 27599, USA}

\author{Katherine A. Newhall}
\affiliation{Department of Mathematics, University of North Carolina, Chapel Hill, NC 27599, USA}

\author{Pedro J. S\'aenz}
 \email[Corresponding author: ]{saenz@unc.edu}
\affiliation{Department of Mathematics, University of North Carolina, Chapel Hill, NC 27599, USA}

\date{December 3, 2026}
\begin{abstract}
Although memory is known to modify stochastic transport, how path memory encoded in a self-generated wave field affects the long-time behavior of a freely moving active particle subjected to external temporal noise remains largely unexplored. We investigate this question by applying prescribed stochastic forcing to walking droplets, active particles propelled by the same wave field that records their past trajectories. Under statistically identical forcing, a model retaining the complete wave history exhibits greater directional persistence and a substantially larger long-time diffusion coefficient than a local approximation that preserves the same preferred-speed dynamics while discarding the distant wave history. We trace this enhanced diffusivity to sharp noise-induced turns that create jerking points. By avoiding destructive interference, waves emitted near these points generate a spatiotemporally nonlocal restoring force that redirects the walker toward its pre-kick direction, thereby opposing reorientation. A reduced model that supplements the local dynamics with this jerking-point force reproduces the enhanced persistence and diffusivity of the complete-history dynamics, identifying this restoring force as their common origin. 

\end{abstract}

\maketitle

\section{Introduction}

Understanding how random perturbations shape particle motion is a central problem across numerous fields, including fluid mechanics \cite{Mason1995,LaPorta2001,Bian2016}, active matter \cite{Howse2007,Buttinoni2012,Scholz2018,Izzet2020,Kiechl2026}, and statistical physics \cite{Chandrasekhar1943,Hanggi1990,Seifert2012}. 
Randomness may enter through temporal fluctuations~\cite{Hanggi2009,Seifert2012} or spatial heterogeneities~\cite{Bouchaud1990,Abraham2024}, with potentially different consequences for transport. 
Here, we focus on temporally fluctuating forces. Under short-correlated forcing, canonical stochastic systems (including passive and active Brownian particles and inertial extensions of both) typically exhibit long-time diffusive scaling~\cite{Einstein1956,Kneller2011,McKinley2018}, while differences in activity and inertia shape their temporal correlations, diffusion coefficients, and, for active particles, the timescales over which ballistic motion gives way to diffusion~\cite{Romanczuk2012,Bechinger2016}.

Systems with memory are attracting growing interest because the particle's past influences its response to fluctuations, generating history-dependent correlations that may enhance, suppress, or qualitatively alter stochastic transport~\cite{Morgado2002,Ghosh2015,McKinley2018,Miyaguchi2022}.
A useful distinction concerns how this history is retained.  In systems with ``dynamical memory'',  past motion persists in slowly relaxing state variables, such as the translational or angular velocity of an inertial particle. Rotational inertia, for example,  can prolong orientational persistence and thereby increase the long-time diffusion coefficient of active particles~\cite{Scholz2018,Lisin2022}. 
In systems with ``path memory'', the current dynamics instead depend on previously visited positions through geometric constraints~\cite{Albers2024,Baschieri2023} or persistent self-generated fields~\cite{Fort2010,Eddi2011,Reid2012,Tweedy2016,DAlessandro2021}.
Swimming oil droplets undergoing negative autochemotaxis provide one example of field-mediated path memory~\cite{Jin2017,Izzet2020}:  repulsion from their chemical trails may produce transient self-caging that reduces long-time diffusion~\cite{Daftari2022e} and even arrests transport on experimental timescales~\cite{Hokmabad2022}. Walking droplets~\cite{Couder2005} realize a fundamentally different form of path memory, in which the past trajectory is encoded in a self-generated wave field~\cite{Eddi2011}. %
Whereas chemical trails exert repulsive forces, the oscillatory wave field can generate both attractive and repulsive forces, with waves emitted along the past trajectory reinforcing or canceling through interference~\cite{Bush2014,Blitstein2024,Blitstein2026}.

\begin{figure}
  \centering
  \includegraphics[scale=1]{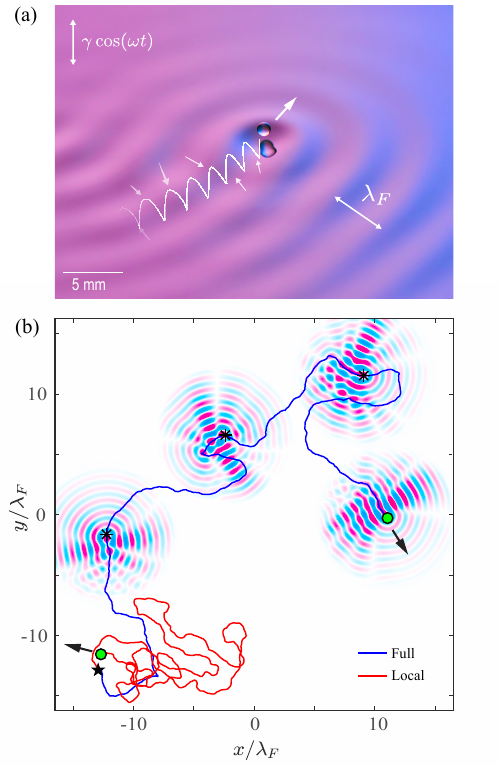}
  \caption{\textbf{Stochastically forced walking droplets.} (\textbf{a}) Experimental image of a walking droplet with the prescribed stochastic forcing represented schematically. Image courtesy of Joseph Clampett (PML). (\textbf{b}) Representative trajectories of the  full (blue, Eq.~\eqref{eq:FW}) and local (red, Eq.~\eqref{eq:LW}) models for \(\Gamma=0.25\), $\kappa_0=1$, and \(\varepsilon = 0.1\), initialized at the same position (black star). Green circles mark the final positions. Contours show snapshots of the  full model's wave field at earlier times, when the walker occupied the positions marked by black asterisks. Over the same time interval, the full model explores a substantially larger region than the local model.
 \label{fig:main_Fig_1}}
\end{figure}

Walking droplets [Fig.\,\ref{fig:main_Fig_1}(a)] are millimetric droplets that bounce indefinitely on the surface of a bath of the same liquid subjected to vertical vibration~\cite{Couder2005}. Each impact excites a localized Faraday wave~\cite{Faraday1831,Benjamin1954} that oscillates subharmonically with characteristic wavelength $\lambda_F$, set by the capillary--gravity dispersion relation~\cite{Kumar1994}. 
Although these waves decay after emission, their lifetime increases as the bath acceleration amplitude $\gamma$ approaches the Faraday threshold $\gamma_F$~\cite{Molacek2013}. This lifetime defines the system's memory~\cite{Eddi2011}. Above the walking threshold $\gamma_W<\gamma<\gamma_F$, the accumulated wave field destabilizes stationary bouncing, causing the droplet to land on sloping portions of its own waves and receive horizontal impulses that sustain its
motion~\cite{Protiere2006,Molacek2013,Oza2013a}. The same wave field thus both `pilots' the droplet and records its past trajectory~\cite{Bush2015}, making walking droplets a distinctive active-particle system with tunable wave-mediated path memory.

Owing to the  coupling between the droplet and its self-generated wave field, walking droplets provide a macroscopic realization of wave--particle duality that exhibits behaviors once associated exclusively with microscopic quantum systems~\cite{Bush2021,Bush2024}. Reported quantum-like signatures in walker transport include diffraction-like scattering through slits~\cite{Couder2006,Pucci2018,Ellegaard2020,Pucci2025} and from standing Faraday waves~\cite{Primkulov2025b,Tadrist2026}, tunneling across submerged barriers~\cite{Eddi2009,Nachbin2017,Tadrist2020,Levinsen2025}, Friedel-like spatial statistics from localized defects~\cite{Saenz2020}, and  quantum-Hall-like jumps in transverse resistivity~\cite{Blitstein2026QHEPreprint}. Previous studies of stochastic-like walker transport have examined either randomness imposed through spatial disorder or irregularity generated intrinsically by the coupled droplet--wave dynamics. Spatial disorder was recently studied using a submerged random topography, producing a macroscopic pilot-wave analog of Anderson localization~\cite{Abraham2024}. At disorder strengths for which a particle without a wave field remains diffusive, the interaction between the walker's long-lived pilot wave and the random topography instead localizes the walker~\cite{Abraham2024}.

 Most other studies of stochastic-like walker dynamics have focused on fluctuations generated intrinsically by the coupled droplet--wave system. At sufficiently high memory, rectilinear walking becomes unstable~\cite{Durey2020,Blitstein2026}, giving rise to speed oscillations, reversals, and erratic reorientations~\cite{Hubert2019,Durey2021}. 
The resulting trajectories are diffusive at long times but become increasingly erratic as memory increases, thereby reducing the diffusion coefficient~\cite{Hubert2019,Durey2021}.
Memory-driven irregular motion also arises when external forces or boundaries repeatedly return the walker to regions where its previously emitted waves persist, including under a confining potential~\cite{Perrard2014,Durey2018,PerrardLabousse2018,Hubert2022,Primkulov2025}, in a rotating frame~\cite{HarrisBush2013,Oza2014}, and within corrals~\cite{Harris2013,CristeaPlaton2018,Saenz2018a}. As memory increases, the quantized states supported in these settings may destabilize into erratic trajectories whose emergent randomness has been attributed to deterministic chaos~\cite{Tambasco2016,Durey2018,Gilet2014},  amplification of weak perturbations~\cite{PerrardLabousse2018}, or effective thermalization by the accumulated wave field~\cite{Hubert2022}. %
Brownian-like transport has also been observed above the Faraday threshold, where spontaneously generated Faraday waves permeate the bath and dominate those excited by droplet impacts~\cite{Tambasco2018,Rahman2023}. The resulting randomness therefore reflects interaction with a background field that no longer primarily records the walker's path.

Unlike studies in which stochastic-like behavior emerges from the intrinsic droplet--wave dynamics, we consider an otherwise stable walker subjected to prescribed stochastic forcing. Direct additive noise has recently been incorporated into pilot-wave models with smooth and singular external potentials~\cite{Nguyen2024,Nguyen2026}, but those studies focused on invariant measures and convergence toward statistical steady states under confinement that dominates the wave force. We instead examine transport in free space [Fig.~\ref{fig:main_Fig_1}(b)], asking how wave-mediated path memory modifies the long-time diffusion generated by prescribed temporal noise.

To answer this question, we compare the canonical stroboscopic model of walking-droplet dynamics~\cite{Oza2013a}, which retains the complete wave-mediated path memory, with its local asymptotic reduction~\cite{Bush2014}, which discards the distant wave history while retaining the leading-order contribution from recently emitted waves that govern the nonlinear relaxation toward the preferred walking speed. Subjecting both models to statistically identical stochastic forcing therefore isolates the effect of nonlocal path memory without altering the local self-propulsion dynamics. 
Both models exhibit diffusive transport at long times, yet the full model has a substantially larger long-time diffusion coefficient [Fig.~\ref{fig:main_Fig_2}] and markedly longer directional persistence [Fig.~\ref{fig:main_Fig_3}]  than the local model.

We trace this difference to a wave-mediated force generated at noise-induced turns. Recent asymptotic analyses show that waves emitted in the distant past generally cancel at the droplet's current position, but that this cancellation can be disrupted near certain points along the past trajectory
~\cite{Blitstein2024,Blitstein2026}. Specifically, sharp reorientations create jerking points, near which rapid changes in the wave-surfing frequency disrupt wave cancellation, leaving a surviving contribution that exerts a spatiotemporally nonlocal force on the droplet~\cite{Blitstein2026}. We show that this force opposes reorientation and redirects the walker toward its pre-turn direction [Fig.~\ref{fig:main_Fig_4}]. Augmenting the local model with the analytically derived jerking-point force yields a reduced model that reproduces the directional persistence and long-time diffusion coefficient of the full model [Fig.~\ref{fig:main_Fig_5}], identifying this restoring force as the mechanism underlying memory-enhanced diffusion.

\section{Stochastically forced pilot-wave models}\label{sec:models}

We first augment the full wave-history model~\cite{Oza2013a} with prescribed stochastic forcing and then introduce  its recent-history asymptotic reduction~\cite{Bush2014} under statistically identical forcing. Since the reduced model preserves the full model's local speed-selection mechanism while discarding the distant wave history, comparing their stochastic transport isolates the influence of spatiotemporally nonlocal wave forces~\cite{Blitstein2024,Blitstein2026}.

\subsection{Full Wave-History Model}

The stroboscopic pilot-wave model of \citet{Oza2013a}, based on the theoretical framework of \citet{Molacek2013}, describes the horizontal motion of a walking droplet on an unbounded, effectively deep fluid bath. The bath is vibrated vertically with acceleration $\gamma\cos(\omega t)$ in the moving frame, where $\gamma$ and $f=\omega/2\pi$ denote the acceleration amplitude and frequency, respectively. In the underlying weakly viscous potential-flow theory, the linearized free surface is parametrically forced by the bath vibration and impulsively excited by droplet impacts modeled as localized pressure sources~\cite{Molacek2013}. Owing to the approximate linearity, the droplet-generated wave field can be expressed as $\mathcal H(\boldsymbol{x},t)=\sum_{t_n<t}h_n(\boldsymbol{x},t;\boldsymbol{x}_n,t_n)$, where $h_n$ is the wave generated by the $n$th bounce at time $t_n$ and position $\boldsymbol{x}_n=\boldsymbol{x}_p(t_n)$, where $\boldsymbol{x}_p(t)\in \mathbb{R}^2$ denotes the horizontal droplet position.

Near the Faraday threshold, each impact generates an axisymmetric, quasi-monochromatic wave that oscillates subharmonically at frequency $f/2$, with  period $T_F=2/f$. Under the point-source approximation, $h_n(\boldsymbol{x},t;\boldsymbol{x}_n,t_n)=\tilde A J_0\left(k_F\left|\boldsymbol{x}-\boldsymbol{x}_n\right|\right)\exp\left[-(t-t_n)/T_M\right]\cos\left(\omega t/2\right)H(t-t_n)$, where $\tilde A$ is determined by the system parameters \cite{Oza2013a}, $J_0$ is the zeroth-order Bessel function of the first kind, $k_F=2\pi/\lambda_F$ is the Faraday wavenumber~\cite{Kumar1994}, and $H(t)$ is the Heaviside function. The wave-decay, or ``memory,'' time is $T_M=T_d/(1-\gamma/\gamma_F)$,  where $T_d$ is the decay time without bath vibration~\cite{Eddi2011,Molacek2013}. We neglect far-field spatial damping~\cite{Oza2013a,Molacek2013,Damiano2016,Tadrist2018}; including it only strengthens the diffusivity enhancement of the full model relative to the local model (Appendix~\ref{app:spatial_damping}).

For resonant $(2,1)$ walkers, impacts occur once per Faraday period $T_F$. Choosing the origin of time such that $t_n=nT_F$, the droplet samples the subharmonic wave field at a fixed phase. Averaging over the vertical dynamics replaces
 $\mathcal H$ by the stroboscopic wave field
$h(\boldsymbol{x},t)= \sum_{t_n<t}
A J_0\!\left(k_F|\boldsymbol{x}-\boldsymbol{x}_n|\right)
\exp\!\left[-(t-t_n)/T_M\right]$, where $A=\tilde A\cos\!\left(\Phi/2\right)$, and $\Phi$ is the mean impact phase. The corresponding  horizontal wave force, proportional to the local wave slope at the droplet, is $\vc{F}_W(t)=-mg\nabla h\left(\xp(t),t\right)$. When the horizontal displacement during one bouncing period is small relative to the Faraday wavelength, $T_F|\dot{\vc{x}}_{p}|\ll\lambda_F$, the discrete impacts may be approximated as a continuous moving wave source~\cite{Oza2013a}, yielding
\begin{equation}
  \label{eq:FW_dim}
\vc{F}_W =-\frac{F}{T_F k_F} \int_{-\infty}^t  \nabla  J_0\left(k_F\left|\boldsymbol{x}_p(t)-\boldsymbol{x}_p\left(t^{\prime}\right)\right|\right)e^{-\frac{t-t^{\prime}}{T_M}}  d t^{\prime},
\end{equation}
where $F=mgA k_F$ is the mean droplet--wave coupling force.

To model externally driven fluctuations, we augment the deterministic pilot-wave equation of \citet{Oza2013a}, which balances droplet inertia, linear drag, and wave-mediated propulsion, with a prescribed stochastic horizontal force:
\begin{equation}
  \label{eq:strobe_dim}
    m \ddot{\vc{x}}_{p}+D \dot{\vc{x}}_{p} =\vc{F}_W+\sqrt{2\sigma}\, \vc{\xi} (t)  
\end{equation}
where $m$ is the droplet mass, $D$ is the time-averaged horizontal drag coefficient, and $\sigma$ controls the noise strength. Dots denote derivatives with respect to time.
We take $\vc{\xi} (t)$ to be isotropic, mean-zero, Gaussian, uncorrelated white noise, satisfying $\left\langle \xi_i(t)\right\rangle=0$ and  $\left\langle \xi_i(t)\xi_j(t')\right\rangle=\delta_{ij}\delta(t-t')
$ for $i,j\in\{1,2\}$, where $\langle\cdot\rangle$ denotes an ensemble average over realizations of the stochastic forcing. 

The  stochastic term may represent either uncontrolled horizontal perturbations arising from residual lateral vibrations, air currents, or deliberately imposed forcing  generated by adding a random lateral component to the shaker motion~\cite{Wilen2026} or applying time-dependent magnetic fields to droplets containing  ferrofluid~\cite{Perrard2014a,Hubert2022}. We assume that $\sigma$ is sufficiently small for the vertical dynamics to remain close to the resonant $(2,1)$ bouncing state, so that the stroboscopic model remains a reasonable averaged description despite small fluctuations in the impact phase. The white-noise approximation further assumes that the forcing correlation time is short relative to the horizontal-relaxation and wave-memory timescales.

In the deterministic limit ($\sigma=0$), stationary bouncing loses stability at the walking threshold~\cite{Oza2013a}
\begin{equation}\label{eq:gw}
\gamma_W = \gamma_F\left( 1- \sqrt{\frac{F k_F T_d^2}{2DT_F}}\right).
\end{equation}
For $\gamma>\gamma_W$, the droplet self-propels and, within the stable walking regime, relaxes toward steady rectilinear motion at a preferred speed set by the balance between wave propulsion and horizontal drag. Stochastic forcing eliminates exact stationary bouncing; $\gamma_W$ nonetheless serves as the reference threshold of the underlying deterministic system. 

Following Refs.~\cite{Oza2018,Durey2020}, we choose $k_{F}^{-1}=\lambda_{F}/(2\pi) $ as the characteristic length and the wave-decay time at the walking threshold as the characteristic time, $T_c= T_M(\gamma_W)=T_d/(1-\gamma_W/\gamma_F)=\sqrt{2 D T_F/(F k_F)}$, where the final equality follows from Eq.~\eqref{eq:gw}.
 Scaling position and time according to $\tilde{\boldsymbol{x}}= k_F\boldsymbol{x}$ and $\tilde t= t/T_c$, and subsequently dropping tildes, yields
\begin{subequations}\label{eq:FW}
\begin{align}
\kappa_{0} \ddot{\vc{x}}_{p}+\dot{\vc{x}}_{p} &=\vc{F}_W+\sqrt{2\varepsilon}\,\vc{\xi}(t), \label{eq:strobe_nondim} \\
\vc{F}_W &=2\,\int_{0}^{\infty}J_{1}(d(s)) \,\vc{\hat{d}}(s) \mathrm{e}^{-(1-\Gamma) s}\ds. \label{eq:FW_nondim}
\end{align}
\end{subequations}
Here,   \(\kappa_0=m/(D T_c)\), $
\Gamma=(\gamma-\gamma_W)/(\gamma_F-\gamma_W)\in[0,1)
$,  and $\varepsilon= \sigma k_F^2 T_c/D^2$ are the dimensionless inertia, memory, and noise strength, respectively. 
In writing Eq.~\eqref{eq:FW_nondim}, we changed variables from the past time $t'$ to the dimensionless elapsed time
$s=(t-t')/T_c$.
Thus, $s=0$ corresponds to the present, while increasing $s$ refers to progressively earlier points along the trajectory. Accordingly, the displacement vector \(\vc{d}(s)=\xp(t)-\xp(t-s)\) connects the current droplet position to its position a time $s$ in the past, while \(d(s)=|\vc{d}(s)|\) and  \(\vc{\hat{d}}(s)=\vc{d}(s)/d(s)\) denote the corresponding distance and direction. Here, $J_1$ is the first-order Bessel function of the first kind, and $\vc{\xi}(t)$  is unit Gaussian white noise in dimensionless time.

In the absence of noise ($\varepsilon=0$), Eqs.~\eqref{eq:FW} admit steady rectilinear solutions with a preferred speed $u_0$~\cite{Oza2013a,Durey2020}. In dimensionless form, this speed is
\begin{equation}\label{eq:u0}
u_{0}=\sqrt{4-(1-\Gamma)^2-(1-\Gamma) \sqrt{(1-\Gamma)^2+8}} / \sqrt{2},
\end{equation}
which increases monotonically from $u_0=0$ at the walking threshold $(\Gamma=0)$ to $u_{0}=\sqrt{2}$ in the long-memory limit $(\Gamma\to1)$.  
The preferred speed is independent of $\kappa_0$, which instead governs the relaxation toward $u_0$. The memory parameter $\Gamma$ thus controls both the preferred speed and the persistence of waves generated along the past trajectory. We henceforth refer to Eqs.~\eqref{eq:FW} as the full wave-history model, or simply the ``full'' model.

\subsection{Local Model}\label{sec:local_model}

The local model approximates the wave force, $\vc{F}_W\approx\vc{F}_L$, by retaining the contribution from the waves emitted in the recent past, over which the trajectory may be treated, to leading order, as rectilinear motion at the droplet's current velocity. Expanding the displacement and direction in 
Eq.~\eqref{eq:FW_nondim} about the present time, $s=0$, gives $\vc{d}(s)
=
s\dot{\vc{x}}_{p}+O(s^2)$, \(d(s)= s\left|\dot{\vc{x}}_p\right| +O(s^2)\) and  \(\vc{\hat{d}}(s)=\dot{\vc{x}}_p/|\dot{\vc{x}}_p|+O(s)\).  Substituting these expressions into Eq.~\eqref{eq:FW_nondim} and evaluating the resulting integral yields the local-wave model,
\begin{subequations}\label{eq:LW}
\begin{align}
  \kappa_{0} \ddot{\vc{x}}_{p}+\dot{\vc{x}}_{p} & =\vc{F}_L + \sqrt{2\varepsilon}\;\vc{\xi}(t), \\
  \vc{F}_L&= 2 \frac{\dot{\vc{x}}_p}{|\dot{\vc{x}}_p|^2}\left[1-\frac{1}{\sqrt{1+\left(|\dot{\vc{x}}_p|/(1-\Gamma)\right)^2}}\right]. \label{eq:F_L}
\end{align}
\end{subequations}
The apparent singularity at $|\dot{\vc{x}}_p|=0$ is removable, with $\vc{F}_L\to\boldsymbol{0}$ as $|\dot{\vc{x}}_p|\to0$.
The local wave force $\vc{F}_L$ depends only on the instantaneous velocity and memory and, together with the linear drag,
produces a nonlinear relaxation toward the same preferred walking speed \(u_0\) as  the full model [Eq.~\eqref{eq:u0}].
Equation~\eqref{eq:F_L} coincides with the leading term in the weak-acceleration expansion  of \citet{Bush2014}. 
The next term in that expansion represents a velocity-dependent added mass,
which we omit because the corresponding reduced model breaks down over part of the parameter range: at sufficiently low inertia or high memory, it predicts a negative effective tangential inertia over a range of speeds (Appendix~\ref{app:added_mass}). 
The wave-mediated response represented by this correction is instead incorporated into the model introduced in Sec.~\ref{sec:mechanism}, which we use to identify the mechanism underlying our findings.
We henceforth refer to the system~\eqref{eq:LW} as the local-wave model, or simply the ``local'' model.

\subsection{Parameter Regime}

\begin{figure*}
  \centering\includegraphics[scale=1]{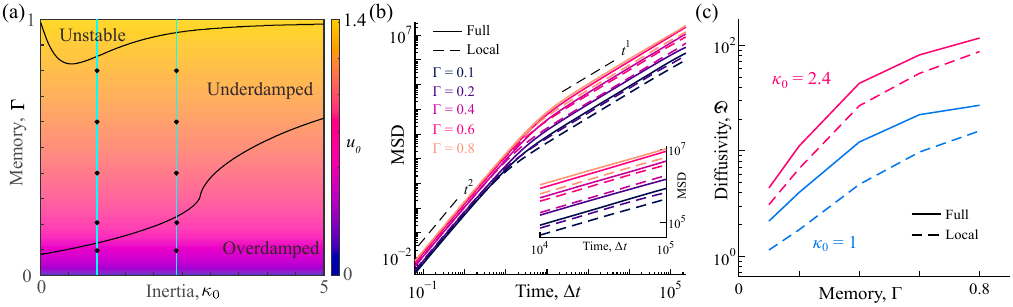}
  \caption{\textbf{Memory-enhanced diffusion.} (\textbf{a}) Overdamped, underdamped, and unstable regimes of rectilinear walking in the  $(\kappa_0,\Gamma)$ parameter plane~\cite{Durey2020}.  Cyan vertical lines indicate the two inertias studied, $\kappa_0=1$ and $2.4$, with sampled memory values (black dots) restricted to the stable regions. The colormap shows the preferred deterministic walking speed $u_0$.
  (\textbf{b}) Mean-squared displacement (MSD) of the full  and local models at different memory values  for \(\kappa_0=1\). The black reference lines indicate ballistic scaling, $\mathrm{MSD}\propto\Delta t^2$, and diffusive scaling, $\mathrm{MSD}\propto\Delta t$. An analogous behavior crossover is observed for $\kappa_0=2.4$.
  (\textbf{c}) Long-time diffusivity  \(\mathfrak{D}\) of the full and local  models for both inertia values,  obtained by fitting $\mathrm{MSD}=4\mathfrak{D}\Delta t$  over the final two decades in the time lag. The full model is consistently more diffusive than the local model. \label{fig:main_Fig_2}}
\end{figure*}

The full and local models are governed by three dimensionless parameters:  memory $\Gamma$, inertia $\kappa_0$, and  noise strength $\varepsilon$.  
We select the memory range using the stability analysis of \citet{Durey2020}, who showed that the response of the full model to a small perturbation may be overdamped, underdamped, or unstable across the $(\kappa_0,\Gamma)$ parameter plane [Fig.~\ref{fig:main_Fig_2}(a)]. In the stable overdamped and underdamped regimes, perturbations to rectilinear walking decay monotonically and through damped in-line speed oscillations, respectively. 
In the unstable regime, by contrast, an instability of the coupled droplet-wave dynamics produces chaotic, run-and-tumble-like trajectories that alternate between rectilinear walking  and erratic motion even when $\varepsilon=0$  \cite{Durey2021,Hubert2019}. 
Restricting our study to the stable region ensures that sustained trajectory fluctuations arise from the prescribed stochastic forcing rather than intrinsic instabilities, allowing us to isolate how path memory modifies the response to that forcing. 

To examine the role of inertia, we consider \(\kappa_0\in\{1.0,2.4\}\), obtained from physical parameters corresponding to small and large experimental droplets, respectively~\cite{Molacek2013}. For both inertia values, we vary \(\Gamma\in[0.1,0.8]\), sampling overdamped and underdamped relaxation while remaining below the instability boundary. This range allows us to test whether the influence of path memory on stochastic transport depends on the character of the deterministic relaxation. 
We set  
\(\varepsilon = 0.1\), which produces appreciable trajectory fluctuations without masking the wave-mediated dynamics. %
Tests over a range of noise strengths show that weaker noise  delays the crossover to diffusive transport and increases the required simulation time, whereas stronger noise eventually overwhelms the wave force,    causing the transport statistics to become largely insensitive to $\kappa_0$ and $\Gamma$.  Details of the numerical implementation are provided in Appendix~\ref{app:numerics}. 

\section{Memory-enhanced diffusion}\label{sec:enhaced_diffusion}

To eliminate the deterministic startup transient, we initialize both models in steady rectilinear motion with \(\dot{\boldsymbol{x}}_p(0)=u_0\boldsymbol{e}_x\). For the full model, we additionally prescribe the prehistory \(\boldsymbol{x}_p(t)=u_0t\boldsymbol{e}_x\) for \(t\leq0\), ensuring that the initial wave field corresponds to steady rectilinear walking. 
The representative trajectories in Fig.~\ref{fig:main_Fig_1}(b) show that the local walker forms tighter loops and remains closer to its initial position, whereas the full walker undergoes longer, straighter excursions.

To quantify the effect of memory on long-time transport, we compute the time-lag mean-squared displacement (MSD) from an ensemble of 300 independently forced trajectories for each parameter combination. Each trajectory is stored at \(N\) times \(q\,\delta t\), with \(q=0,\ldots,N-1\). At lag \(\Delta t=k\,\delta t\), the MSD is
\begin{equation}\label{eq:msd}
  \mathrm{MSD}(\Delta t)=\Bigl\langle\frac{1}{N-k}\sum_{q=0}^{N-k-1}
  \bigl|\vc{x}_p\bigl((q+k)\,\delta t\bigr)-\vc{x}_p(q\,\delta t)\bigr|^{2}\Bigr\rangle ,
\end{equation}
where the sum averages over all pairs of stored positions separated by \(\Delta t\) along each trajectory, and \(\langle\cdot\rangle\) denotes the subsequent average over the ensemble of trajectories.  By using all available position pairs rather than only displacements measured from the start of each simulation, this time-lag estimator improves the statistical precision of the MSD without requiring additional trajectories~\cite{QIAN1991910}. We verified that the diffusivity obtained from this estimator agrees within uncertainty with that obtained from the ensemble MSD measured relative to the initial position.

Figure~\ref{fig:main_Fig_2}(b) compares the MSDs of the full [Eq.~\eqref{eq:FW}] and local [Eq.~\eqref{eq:LW}] models. Both exhibit the same short-time ballistic scaling, \(\mathrm{MSD}(\Delta t)\simeq \langle u^2\rangle\Delta t^2\), where \(\langle u^2\rangle\) is the mean squared speed. Under noise, \(\langle u^2\rangle\) exceeds \(u_0^2\) [Eq.~\eqref{eq:u0}] at low memory, where speed selection is weaker, with \(\langle u^2\rangle/u_0^2=1.6\mbox{--}2\)
 at \(\Gamma=0.1\), compared with $1.05\mbox{--}1.12$ at \(\Gamma=0.8\). 
At long time lags, both models cross over to diffusive scaling, \(\mathrm{MSD}(\Delta t)\simeq4\mathfrak{D}\Delta t\), from which we estimate the diffusivity \(\mathfrak{D}\) for each model and parameter combination. Across the parameter combinations considered, the transition between overdamped and underdamped deterministic relaxation produces no qualitative change in these transport trends. Figure~\ref{fig:main_Fig_2}(c) summarizes the long-time diffusivities. For both models, \(\mathfrak{D}\) increases with memory and inertia; most notably, however, the full model is substantially more diffusive than the local model throughout the parameter regime considered.

\begin{figure*}
  \includegraphics[scale=1]{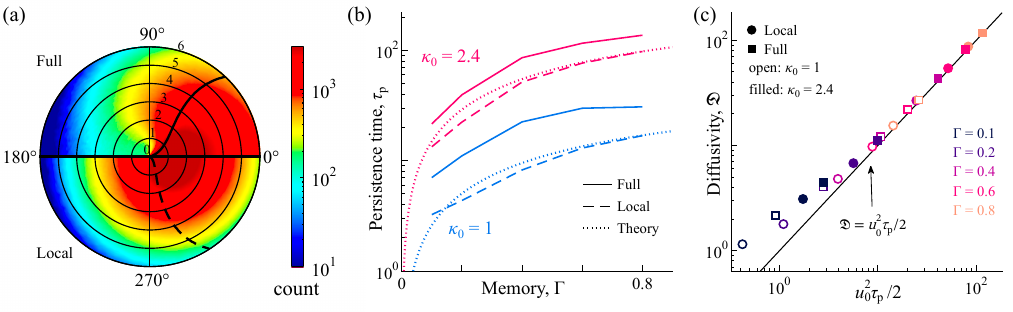}
  \caption{\textbf{Enhanced orientational persistence.} 
    (\textbf{a}) Position histograms of trajectory segments extracted from simulations at $\Gamma=0.4$ and $\kappa_0=1$ for the full (top) and local (bottom) models. Each segment is translated to start at the origin and rotated so that its initial direction is horizontal. Segments span a fixed time interval, chosen so that their mean path length is eight wavelengths, and are selected without overlap. This duration substantially exceeds the wave-memory time \(T_M\) throughout the parameter range studied, so the waves present at any point along one segment have long decayed by the corresponding point of the next one. Both distributions are statistically symmetric about the horizontal axis; only the upper half of the full-model histogram and the lower half of the local-model histogram are shown to facilitate comparison. Positions are normalized by \(\lambda_F\), and colors indicate counts on a logarithmic scale. Black curves indicate the angular spread $\pm\sigma_\theta(r)$, where $\sigma_\theta(r)$ is the standard deviation of the position angle within each radial bin. The narrower distribution of the full model indicates greater directional persistence.
  (\textbf{b}) Orientational persistence time  $\tau_p$ versus memory $\Gamma$ for the full and local models at $\kappa_0=1$ and $2.4$, compared with the local-model prediction in Eq.~\eqref{eq:tau_p}. The full model exhibits longer persistence throughout the parameter range considered.
  (\textbf{c}) Measured diffusivity $\mathfrak{D}$ versus $u_0^2\tau_p/2$ for both models, where $u_0$ is the preferred walking speed [Eq.~\eqref{eq:u0}]. The data lie close to the black identity line, corresponding to the active-Brownian prediction [Eq.~\eqref{eq:D_local}].
  \label{fig:main_Fig_3}}
\end{figure*}

The dependence of $\mathfrak{D}$ on memory has two conceptually distinct origins. First, increasing $\Gamma$ raises the preferred speed $u_0$ in both models through the recent-wave contribution retained in $\vc{F}_L$. Second, the full model contains additional forces generated by the distant wave history. The spatial distributions in Fig.~\ref{fig:main_Fig_3}(a) illustrate the resulting difference in directional persistence: for the same parameters and preferred speed, the full-model trajectories remain more narrowly aligned with their initial direction than the local-model trajectories. We first use the local model to rationalize the effects of preferred speed and inertia before quantifying this additional persistence.

For the local model under weak noise, the droplet speed remains close to the preferred walking speed $u_0$ [Eq.~\eqref{eq:u0}]. 
Letting $\theta(t)$ denote its instantaneous direction, we define the tangent and normal unit vectors
$\vc{\hat{t}}(t)=(\cos\theta,\sin\theta)$ and
$\vc{\hat{n}}(t)=(-\sin\theta,\cos\theta)$, so that
$\dot{\vc{x}}_p(t)\simeq u_0\vc{\hat{t}}(t)$. Differentiating gives
\(\ddot{\vc{x}}_p\simeq u_0\dot{\theta}\,\vc{\hat{n}}\).
Because the local wave force and linear drag are tangent to the trajectory, projecting Eq.~\eqref{eq:LW} onto
\(\vc{\hat{n}}\) yields
\begin{equation}
\dot{\theta}
=
\frac{\sqrt{2\varepsilon}}{\kappa_0u_0}\,\xi_\theta(t),
\end{equation}
where $\xi_\theta=\vc{\xi}\cdot\vc{\hat{n}}$ is unit white noise. To leading order, the local model therefore reduces to an active Brownian particle~\cite{Romanczuk2012,Bechinger2016} with 
$\dot{\vc{x}}_p=u_0\vc{\hat{t}}(t)$ and
$\dot{\theta}=\sqrt{2/\tau_p}\,\xi_\theta(t)$. The orientational persistence time is therefore
\begin{equation}\label{eq:tau_p}
\tau_p=\frac{\kappa_0^2u_0^2}{\varepsilon},
\end{equation}
and the corresponding long-time diffusion coefficient is
\begin{equation}\label{eq:D_local}
\mathfrak{D}
=
\frac{u_0^2\tau_p}{2}
=
\frac{\kappa_0^2u_0^4}{2\varepsilon}.
\end{equation}
Thus, for the local model, $\tau_p$ increases quadratically with both inertia and preferred speed, while $\mathfrak{D}$ increases quadratically with inertia and quartically with preferred speed. Because $u_0$ increases with memory, both quantities are expected to increase with $\Gamma$ even in the absence of distant wave-history effects.

We test these predictions by extracting the orientational persistence time from the velocity-orientation correlation function (OCF) 
\begin{equation}
C(\Delta t)=\langle\hat{\vc{v}}(t) \cdot \hat{\vc{v}}(t+\Delta t)\rangle,
\end{equation}
where
$\hat{\vc{v}}=\dot{\vc{x}}_p/|\dot{\vc{x}}_p|$ is the unit velocity vector and $\langle\cdot\rangle$ denotes an average over time \(t\) and the ensemble of trajectories. We estimate the velocity from the stored positions as \(\vc{v}(t)=(\vc{x}_p(t)-\vc{x}_p(t-\delta t))\,/\,\delta t\), where \(\delta t=2^{-4}\) is the storage interval (Appendix~\ref{app:numerics}, at most \(2\,\%\) of \(\tau_p\)). We  obtain $\tau_p$ by a one-parameter least-squares fit of
$C(\Delta t)\simeq\exp(-\Delta t/\tau_p)$ over all time lags up to the first at which the measured correlation falls below \(0.05\approx e^{-3}\), corresponding to approximately three decay times.

 Figure~\ref{fig:main_Fig_3}(b) compares the measured persistence times with the local-model prediction in Eq.~\eqref{eq:tau_p}.  The prediction agrees with the local-model simulations, with the agreement improving as memory increases,  whereas the full model exhibits consistently longer persistence.  Figure~\ref{fig:main_Fig_3}(c) shows that the measured diffusivities of both models lie close to the active-Brownian prediction $\mathfrak{D}=u_0^2\tau_p/2$.
 The agreement improves at higher memory because the instantaneous speed remains closer to the preferred value $u_0$, making the constant-speed approximation more accurate.
Notably, this collapse shows that the enhanced diffusivity of the full model is quantitatively accounted for by its longer orientational persistence.

It is worth noting that translational inertia affects $\tau_p$ and $\mathfrak D$ here, whereas it does not affect the long-time diffusivity of a conventional active Brownian particle. In conventional overdamped active-Brownian models, rotational noise acts directly on the particle orientation, so the persistence time is prescribed independently of the translational dynamics. Indeed, \citet{Scholz2018} showed that, in the absence of rotational inertia, the diffusivity reduces to the overdamped active-Brownian result even when translational inertia is present.
In the local walker model, by contrast, stochastic forcing perturbs the velocity vector itself rather than an independent orientation, so  inertia and speed both affect reorientation. %
Greater inertia reduces the velocity change produced by a given noise impulse, while a higher walking speed reduces the angular deflection produced by a given transverse velocity change. These local effects explain the trends common to both models, but not why the full model retains its direction for longer under the same forcing. We next identify the wave-mediated mechanism responsible for this additional persistence.

\begin{figure*}
  \includegraphics[scale=1]{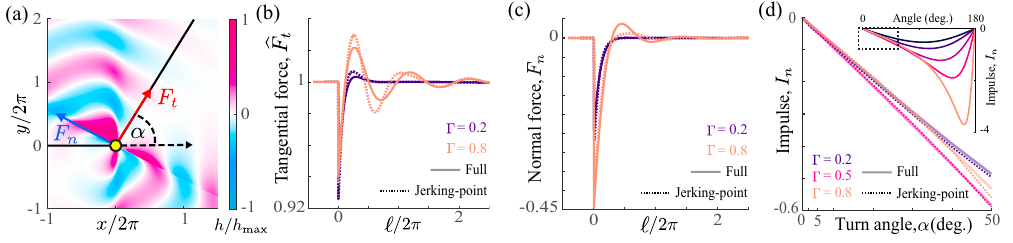}
  \caption{\textbf{Wave-mediated restoring force at a prescribed turn.} All prescribed trajectories are traversed at the preferred walking speed $u_0(\Gamma)$. (\textbf{a}) Schematic of a sharp turn of angle \(\alpha=60^\circ\) at \(\Gamma=0.8\), overlaid on the resulting wave perturbation from the jerking point at the turn. Red and blue arrows indicate the tangential and normal components of the wave force, respectively. The turn angle \(\alpha\) is measured from the pre-turn heading (dashed line). The colorbar shows the wave height normalized by its maximum. 
  (\textbf{b},\textbf{c}) Tangential and normal wave forces, respectively, for the full and jerking-point models at different memory values. The forces are plotted against the distance traveled since a $20^\circ$ turn, $\ell(t)=u_0t$, with $t=0$ at the turn.  
  The tangential force is normalized by its full-model value for steady rectilinear walking at the same speed. 
  (\textbf{d}) Post-turn  normal impulse \(I_{n} = \int_{0}^{\infty}
{F}_n(t)\,\mathrm{d}t\) vs turn angle for the full and jerking-point  models at different memory values. The models agree closely for \(0^\circ\le\alpha\le 50^\circ\). The inset shows the full-model impulse up to \(180^\circ\) for the memory values sampled in Fig.~\ref{fig:main_Fig_2}.
\label{fig:main_Fig_4}}
\end{figure*}

\section{Wave-Mediated Restoring Force}\label{sec:mechanism}

To identify the wave-mediated mechanism responsible for the full model's longer directional persistence, we use the asymptotic force decomposition  $\boldsymbol{F}_W\approx\boldsymbol{F}_L+\boldsymbol{F}_N$ developed by \citet{Blitstein2024,Blitstein2026}. Beyond the local contribution $\boldsymbol{F}_L$, this framework identifies  spatiotemporally nonlocal contributions $\boldsymbol{F}_N$ that arise  when waves emitted in the distant past fail to cancel through destructive interference, allowing waves emitted near specific points along the past trajectory to exert a force at the droplet's current position. 
These surviving contributions may be associated with stationary points \cite{Blitstein2024} and jerking points \cite{Blitstein2026}.
We show that noise-induced turns create jerking points whose wave contributions generate a restoring force, denoted $\boldsymbol{F}_{JP}$, that opposes reorientation. %

\subsection{Reduced Jerking-Point Model}

For large $d$, the asymptotic form  $J_1(d)\sim \mathcal{A}(d)\cos(d+\phi)$, with slowly varying amplitude $\mathcal{A}(d)$, allows us to interpret $d(s)$ as the oscillation phase of the integrand in Eq.~\eqref{eq:FW_nondim} and $d'(s)$ as its frequency with respect to elapsed time.  This ``wave-surfing frequency'' measures how rapidly the walker traverses the spatial oscillations of its previously emitted waves~\cite{Blitstein2026}. During steady rectilinear walking,  $d'(s)=u_0$ is constant, and contributions from waves generated in the distant past therefore largely cancel at the droplet's current position through destructive interference. Recently emitted waves avoid this cancellation because their contributions span only a small phase interval, producing the local force $\boldsymbol{F}_L$ retained in the local model [Eq.~\eqref{eq:LW}]~\cite{Bush2014,Labousse2014}.

\citet{Blitstein2026} showed that  distant-wave cancellation can be disrupted at jerking points, locations relative to which the wave-surfing frequency $d'(s)$ changes rapidly. This change creates an imbalance between the signed areas of neighboring crests and troughs of the integrand, leaving a net contribution through a mechanism termed anomalous interference. The resulting wave force is denoted $\boldsymbol{F}_{JP}$. Notably, the expression for the wave-surfing frequency   $d'(s) = \dot{\bm{x}}_p(t-s)\cdot \hat{\bm{d}}(s)$ shows that rapid frequency changes can arise  from  changes in speed or direction. In particular, a sharp turn can create a jerking point even at constant speed by changing the angle between the past velocity $\dot{\bm{x}}_p(t-s)$ and the displacement direction  $\hat{\bm{d}}(s)$.

To approximate the force associated with the $j$th jerking point,  we identify the two extrema bounding a rapid change in $d'(s)$, with values $d'_{Lj}=d'(s_{Lj})$ and $d'_{Rj}=d'(s_{Rj})$. Between these extrema, we approximate the frequency as piecewise constant,
\begin{equation}
   d'(s)\approx
\begin{cases}
d'_{Lj}, & s_{Lj}\leq s<s_j,\\
d'_{Rj}, & s_j<s\leq s_{Rj},
\end{cases}
\end{equation}
 where $s_j$ locates the jerking point in elapsed time. We choose $s_j$  by balancing the integrated approximation error on either side: $\int_{s_{Lj}}^{s_j}|d'(s)-d'_{Lj}|\dd s = \int_{s_j}^{s_{Rj}}|d'(s)-d'_{Rj}|\dd s$. 
 Since the displacement direction $\hat{\boldsymbol{d}}(s)$ can also vary rapidly near a noise-induced turn, we use the two-sided formulation of \citet{Blitstein2026}  and likewise approximate this direction as piecewise constant across $s_j$, with representative values $\hat{\boldsymbol{d}}_{Lj}$ and $\hat{\boldsymbol{d}}_{Rj}$. 
 Each is obtained by averaging $\boldsymbol{d}(s)$ over a  window of path length $\ell_A=2\pi(0.11+0.1\,\Gamma)$ on the corresponding side of $s_j$ and normalizing the resulting vector. This length is chosen to scale with memory and is calibrated against the prescribed-turn response in the next subsection, with the same values then used in freely evolving  stochastic simulations [Appendix~\ref{app:jerking_point}].

 Evaluating the endpoint contributions on either side of each jerking point and summing over all such points yields
\begin{equation}
  \label{eq:F_JP}
  \begin{aligned}
  \vc{F}_{JP} \;\sim\; 2\sum_j &\Bigl[
    D_{Lj}\,J_1\!\bigl(d(s_j)+\theta_{Lj}\bigr)\,\vc{\hat{d}}_{Lj}\\
    &\;-\;
    D_{Rj}\,J_1\!\bigl(d(s_j)+\theta_{Rj}\bigr)\,\vc{\hat{d}}_{Rj}
  \Bigr] e^{-(1-\Gamma) s_j},
  \end{aligned}
\end{equation}
where the amplitude factors $D_{Xj}$ and phase shifts $\theta_{Xj}$ are defined by 
\begin{equation}
  \label{eqn:Dj_twosided}
  \frac{1}{i\,d^{\prime}_{Xj}-(1-\Gamma)}=D_{Xj}\,e^{i\theta_{Xj}},\qquad X\in\{L,R\},
\end{equation}
with $i$ denoting the imaginary unit.
The sum in Eq.~\eqref{eq:F_JP} includes all past jerking points. In the numerical implementation, we use the same history cutoff as for the full-model wave integral, beyond which contributions are negligible owing to exponential wave decay. Keeping only the most recent jerking points is insufficient to reproduce the full-model behavior in the regime studied [Appendix~\ref{app:jerking_point}].

Adding this force to the local model yields the reduced jerking-point model,
\begin{equation}\label{eq:MM}
  \kappa_{0} \ddot{\vc{x}}_{p}+\dot{\vc{x}}_{p}  =\vc{F}_L + \vc{F}_{JP} + \sqrt{2\varepsilon}\;\vc{\xi}(t) .
  \end{equation}
This model preserves the local speed-selection dynamics while incorporating distant-history contributions through  \(\boldsymbol{F}_{JP}\).  As discussed by \citet{Blitstein2026}, the contribution from the most recent jerking point also accounts for the added mass discussed in Sec.~\ref{sec:local_model}. The force from this point depends on the change between the droplet’s past velocity, associated with the most recent extrema of $d'(s)$, and its current velocity. This velocity change reflects the droplet's recent acceleration, while the resulting wave force represents the added-mass response to that acceleration. The jerking-point formulation thus provides a means of describing the added-mass response beyond the weak-acceleration limit considered by \citet{Bush2014}. Numerical implementation details are provided in Appendix~\ref{app:jerking_point}.

\subsection{Restoring Response to a Prescribed Turn}

To illustrate the influence of geometric jerking points, we  prescribe a trajectory containing an instantaneous turn of angle $\alpha$, traversed at the preferred walking speed $u_0(\Gamma)$ [Fig.~\ref{fig:main_Fig_4}(a)]. The turn idealizes a brief kick that reorients the walker without changing its speed, creating a geometric jerking point at the turn location. We evaluate the full wave force $\boldsymbol{F}_W$ [Eq.~\eqref{eq:FW_nondim}] and its approximation $\boldsymbol{F}_L+\boldsymbol{F}_{JP}$ [Eqs.~\eqref{eq:F_L} and \eqref{eq:F_JP}] along the  trajectory, decomposing each into components \(F_t\) and \(F_n\) tangential and normal to the post-turn direction. 
Since the local force $\boldsymbol{F}_L$ is parallel to the velocity,  its normal component vanishes, $F_{L,n}=0$, while its tangential component $F_{L,t}$ remains constant at the prescribed speed. Any post-turn normal force or transient tangential response in the reduced model therefore arises entirely from  $\boldsymbol{F}_{JP}$.

Figure~\ref{fig:main_Fig_4}(b) shows the tangential forces from the full and jerking-point models for $\alpha=20^\circ$, normalized by the steady rectilinear value of the full model.
Immediately after the turn, the force exhibits a pronounced negative peak  that would decelerate a freely moving droplet,  followed by decaying oscillations whose amplitude and persistence  increase with memory. This response is consistent with the previously reported in-line speed oscillations~\cite{Durey2020,Wind-Willassen2013,Bacot2019,Saenz2020}, whose connection to anomalous interference at jerking points was established by \citet{Blitstein2026}. The reduced model captures the response, with some phase and amplitude discrepancies that are more noticeable at high memory (\(\Gamma=0.8\)). Since the prescribed post-turn motion is rectilinear and at constant speed, this response isolates the influence of the single geometric jerking point at the turn. In freely evolving simulations, however, secondary jerking points can arise when the wave force changes the walker's speed or direction.

Notably, the normal wave force likewise exhibits a pronounced negative peak immediately after the turn [Fig.~\ref{fig:main_Fig_4}(c)]. Opposing  the imposed reorientation, this force would redirect a freely moving walker toward its pre-turn direction. At high memory, the peak is followed by an   oscillatory response that would drive transient lateral oscillations in a freely moving walker. 
The jerking-point model captures the dominant restoring peak and subsequent oscillations, identifying anomalous interference at the turn as the origin of the leading transverse response.
 The same mechanism accounts for the non-specular reflection of walkers from an infinite potential wall~\cite{Blitstein2026}. Here, this restoring response suggests a mechanism for the full model's longer directional persistence and enhanced diffusivity, which we test below using freely evolving trajectories.

To quantify the restoring response and assess the jerking-point approximation across turn angles, we compute the normal impulse,
$
I_{n} = \int_{0}^{\infty}
{F}_n(t)\,\mathrm{d}t,
$
with $t=0$ at the turn. For the full model, this impulse can be computed exactly 
[Appendix~\ref{app:turn_impulse}]:
\begin{equation}\label{eq:In_main}
  I_n(\alpha)=-\frac{2u_0\sin\alpha}
      {\sqrt{(1-\Gamma)^2+u_0^2}\,\bigl[2(1-\Gamma)^2+u_0^2(1+\cos\alpha)\bigr]} ,
\end{equation}
For the jerking-point model, we integrate numerically until the impulse converges.

The magnitude of the full-model impulse varies nonmonotonically with angle [Fig.~\ref{fig:main_Fig_4}(d), inset]: it vanishes for an unperturbed trajectory $(\alpha=0^\circ)$, reaches a maximum at an intermediate angle $\alpha_*(\Gamma)$, given by Eq.~\eqref{eq:alpha_star} in Appendix~\ref{app:turn_impulse}, and returns to zero for complete reversal $(\alpha=180^\circ)$, when reflection symmetry precludes a normal force.
For \(\alpha<\alpha_*\), larger reorientations generate a stronger restoring impulse. At small angles, this increase is approximately proportional to the turn angle, \(I_n\simeq-u_0\alpha\,[(1-\Gamma)^2+u_0^2]^{-3/2}\), with \(\alpha\) measured in radians. 
The proportionality coefficient depends only weakly on memory, so the impulse curves nearly coincide in this regime.

The jerking-point model reproduces the full-model normal impulse to within $6\%$ for $10^\circ\leq\alpha\leq50^\circ$ across the memory values examined [Fig.~\ref{fig:main_Fig_4}(d)].
Discrepancies grow at larger turning angles as stationary-point contributions become important. These additional nonlocal forces arise through constructive interference where the wave-surfing frequency vanishes~\cite{Blitstein2024}. Their influence becomes appreciable even before stationary points formally appear for turns exceeding \(90^\circ\). These contributions must be combined with the jerking-point force for a more complete asymptotic approximation~\cite{Blitstein2026}, but are omitted from the present model because the weak stochastic forcing typically induces small-angle deflections, well below the angles at which stationary-point contributions become important. 
 
For the noise strength considered here, the typical reorientation angles observed in the freely evolving trajectories are small [Fig.~\ref{fig:main_Fig_3}a]. The standard deviation of the heading change over one time unit ranges from  \(7^\circ\) to \(35^\circ\) for \(\Gamma=0.2-0.8\) at both inertia values, and reaches a maximum of \(43^\circ\) at \(\Gamma=0.1\). These angular scales motivate the test in the next subsection: whether the jerking-point model, which captures the restoring impulse at moderate prescribed turn angles, also recovers the enhanced transport of freely evolving walkers.

\subsection{Recovery of Memory-Enhanced Diffusivity}\label{sec:recovery}

\begin{figure*}
  \includegraphics[scale=1]{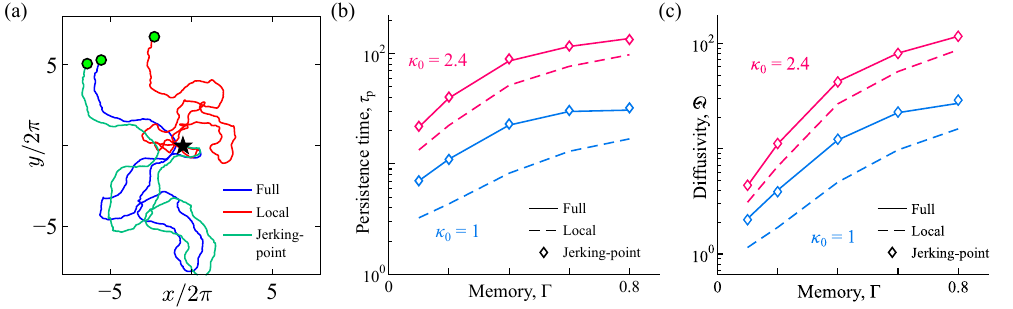}
 \caption{\textbf{Jerking-point force recovers memory-enhanced diffusivity.}
(\textbf{a}) Representative freely evolving trajectories of the full, local, and jerking-point models at $\Gamma=0.2$, $\kappa_0=1$, and $\varepsilon=0.1$, driven by the same noise realization and shown over the same time interval. The star marks their common starting position, and circles mark their final positions. The jerking-point trajectory follows the full-model trajectory more closely than the local-model trajectory.
(\textbf{b}) Orientational persistence time $\tau_p$ versus memory $\Gamma$ for the three models at $\kappa_0=1$  and $2.4$.
(\textbf{c}) Corresponding long-time diffusivity $\mathfrak{D}$.
The jerking-point model closely reproduces both the longer directional persistence and the enhanced diffusivity of the full model.\label{fig:main_Fig_5}}
\end{figure*}

We next simulate freely evolving trajectories of the jerking-point model [Eq.~\eqref{eq:MM}] using the same noise statistics, initial conditions, and parameter values as for the full and local models, retaining the averaging lengths determined from the prescribed-turn impulse comparison without further adjustment. Representative trajectories [Fig.~\ref{fig:main_Fig_5}(a)] show that adding $\boldsymbol{F}_{JP}$  to the local dynamics recovers the longer, straighter excursions characteristic of the full model. 
Across the sampled memory and inertia values, the jerking-point model also closely reproduces the full model's persistence time, whereas the local model reorients more rapidly [Fig.~\ref{fig:main_Fig_5}(b)]. This agreement supports the jerking-point restoring force as the mechanism responsible for the full model's longer directional persistence.

The agreement extends to the long-time diffusivity [Fig.~\ref{fig:main_Fig_5}(c)]. Whereas the local model underestimates the full-model diffusivity by $26$-$60\,\%$, the jerking-point model reproduces it within the estimated statistical uncertainty of approximately $3\,\%$ across both overdamped and underdamped relaxation regimes. The exception is $\Gamma=0.8$ at $\kappa_0=1$, where the jerking-point model  overestimates the diffusivity by $7\,\%$. Moreover,  the approximately memory-independent relative enhancement observed in the transport statistics [Fig.~\ref{fig:main_Fig_5}(c)] is consistent with weak memory dependence of the small-angle restoring impulse [Fig.~\ref{fig:main_Fig_4}(d)]. %
Since all three models share the same local speed-selection mechanism, the recovery of both persistence and diffusivity  identifies the spatiotemporally nonlocal restoring force generated at noise-induced jerking points as the dominant mechanism underlying the memory-enhanced transport in these wave-dressed active particles.

\section{Discussion and Conclusions }\label{sec:discussion}

We have investigated how wave-mediated path memory modifies the transport of walking droplets subjected to prescribed stochastic forcing. Restricting the study to stable rectilinear walking  \cite{Durey2020} separates the response to external noise from irregular motion generated by intrinsic droplet--wave instabilities \cite{Hubert2019,Durey2021}.
Comparing  a full wave-history model [Eq.~\eqref{eq:FW}]~\cite{Oza2013a} with its local reduction [Eq.~\eqref{eq:LW}]~\cite{Bush2014} distinguishes the effects of preferred speed and inertia, common to both models, from those of distant path memory. Both models exhibit long-time diffusion, but under statistically identical forcing, the full model follows straighter trajectories [Fig.~\ref{fig:main_Fig_1}], has a longer orientational persistence time \(\tau_p\) [Fig.~\ref{fig:main_Fig_3}], and consequently a larger diffusivity \(\mathfrak{D}\) [Fig.~\ref{fig:main_Fig_2}]. Thus, distant path memory enhances spatial exploration without changing the observed long-time diffusive scaling.

We identify anomalous interference at noise-induced turns as the mechanism underlying this enhancement. Rapid reorientations create geometric jerking points, where the cancellation of past waves is disrupted through the mechanism described by \citet{Blitstein2026}.
The surviving wave contribution generates a spatiotemporally nonlocal restoring force $\boldsymbol{F}_{JP}$ [Eq.~\eqref{eq:F_JP}] that opposes the turn and redirects the droplet  toward its pre-turn direction. 
Prescribed-turn calculations show that this force captures the dominant transverse response of the full wave field at moderate turn angles, comparable to the reorientation scales observed in stochastic trajectories [Fig.~\ref{fig:main_Fig_4}].
Adding the jerking-point force to the local model recovers both the longer directional persistence and enhanced diffusivity of freely evolving droplets in the full model [Fig.~\ref{fig:main_Fig_5}], demonstrating that this wave-mediated restoring response is sufficient to reproduce the transport enhancement.

These results demonstrate the utility of the asymptotic force-decomposition framework developed by \citet{Blitstein2024,Blitstein2026} in providing a mechanistic understanding of history-dependent dynamics by associating specific features of the past trajectory with spatiotemporally nonlocal forces. More broadly, the transport-promoting role of wave-mediated path memory found here contrasts with the disorder-induced localization reported  by \citet{Abraham2024} for walkers moving over a submerged random topography. In that setting, irregular spatial variations in bath depth deform the wave field and localize walkers under conditions for which  self-propelled particles without a wave field remain diffusive. Here, spatially homogeneous temporal forcing acts directly on the walker without modifying the form of the  wave sources.  The resulting trajectory fluctuations are encoded in the wave field, whose response suppresses reorientation and increases diffusivity. 
The enhancement also contrasts with autochemotactic droplets, whose self-generated chemical trails can temporally suppress diffusion through repulsion and transient self-caging~\cite{Daftari2022e}. Together, these examples emphasize that the effect of path memory on transport depends not only on how randomness enters the dynamics, but also on how the field stores the particle's past motion and couples back to it.

Despite their inertia and, for the full and jerking-point models, history-dependent wave forces, all three models yield diffusivities close to the active-Brownian relation \(\mathfrak{D}=u_0^2\tau_p/2\)  [Fig.~\ref{fig:main_Fig_3}(c)]. Their long-time diffusivity is thus well described by the preferred walking speed and measured orientational persistence time, even though a conventional overdamped active Brownian particle has neither inertia nor a wave field~\cite{Scholz2018,Lowen2020}. Memory can introduce additional decay timescales in velocity~\cite{Caprini2024} and orientational correlations~\cite{Ghosh2015,Sprenger2022}. Here, by contrast, the measured orientational correlations remain dominated by a single exponential decay, suggesting that distant path memory primarily increases the persistence time rather than producing a separately resolved decay timescale in the regime studied. Results for linear models with exponentially decaying memory kernels~\cite{McKinley2018} do not directly extend to the walker's nonlinear path memory, while existing rigorous results for stochastically forced pilot-wave models concern long-time statistics under strong confinement~\cite{Nguyen2024,Nguyen2026}. 
Understanding why the effective active-Brownian description remains accurate for freely moving walkers, and when speed fluctuations or more complex orientational correlations invalidate it, remains an open theoretical question.

These findings motivate further investigations of stochastic transport within the walking-droplet system and beyond it. Extending the analysis into the unstable high-memory regime could reveal how prescribed stochastic forcing interacts with the intrinsic chaotic reorientations of the coupled droplet--wave dynamics \cite{Durey2020}. In settings that support orbital motion, other spatiotemporally nonlocal forces, those associated with stationary points~\cite{Blitstein2024},  may dominate or compete with those generated from jerking-point forces. How these contributions  shape stochastic transport remains an open question. Finally, since the transport-enhancement mechanism identified here arises from generic features of wave superposition, our results motivate examining how other wave-dressed active-particle systems~\cite{Roh2019,Benham2022,Gsell2025,Harris2025} respond to stochastic forcing.

\vspace{8pt}

\textbf{Acknowledgments.} P.J.S.~gratefully acknowledges the generous financial support of the U.S. Office of Naval Research through Grant No N00014-26-1-2109, the U.S. National Science Foundation through CMMI-2321357 and CAREER award CBET-2144180,  and the Alfred P. Sloan Foundation through a Sloan Research Fellowship.

\appendix

\section{Numerical Implementation}\label{app:numerics}

\subsection{Time-Integration Scheme}

All three models can be written as
\begin{equation}\label{eq:app_motion}
  \kappa_{0}\,\ddot{\vc{x}}_{p}+\dot{\vc{x}}_{p}
  =\vc{\mathcal{F}}+\sqrt{2\varepsilon}\,\vc{\xi}(t),
\end{equation}
where \(\boldsymbol{\mathcal F}=\boldsymbol{F}_W\), \(\boldsymbol{F}_L\), or \(\boldsymbol{F}_L+\boldsymbol{F}_{JP}\) 
 for the full [Eq.~\eqref{eq:FW_nondim}], 
local [Eq.~\eqref{eq:F_L}] and jerking-point 
[Eq.~\eqref{eq:F_JP}] models, respectively. Following the deterministic implementation of \citet{Oza2014}, we rewrite Eq.~\eqref{eq:app_motion} as a first-order system for position and velocity and integrate with a fixed timestep $h$. We use
fourth-order Adams--Bashforth integration for the deterministic drift and  Euler--Maruyama increments for the additive stochastic forcing. With $\vc{x}_n$ and $\boldsymbol{v}_n$ approximating the position and velocity at $t_n=nh$, the updates are
\begin{equation}\label{eq:app_scheme}
\begin{aligned}
  \vc{x}_{n+1} &= \vc{x}_n+h\sum_{j=0}^{3}\beta_j\,\boldsymbol{v}_{n-j},\\
  \boldsymbol{v}_{n+1} &= \boldsymbol{v}_n
    +\frac{h}{\kappa_0}\sum_{j=0}^{3}\beta_j\bigl(\vc{\mathcal F}_{n-j}-\boldsymbol{v}_{n-j}\bigr)
    +\frac{\sqrt{2\varepsilon}}{\kappa_0}\,\Delta\vc{W}_n.
\end{aligned}
\end{equation}
Here,  $(\beta_0,\beta_1,\beta_2,\beta_3)=(55,-59,37,-9)/24$, and the independent Wiener increments satisfy $\Delta\vc{W}_n\sim\mathcal{N}(\vc{0},h\,\mathbf{I})$. The force $\vc{\mathcal F}_n$ is evaluated using the current velocity and, for the full and jerking-point models, the stored trajectory history. The three earlier drift values required for initialization are obtained from the prescribed
rectilinear prehistory $\vc{x}_p(t)=u_0t\,\vc{e}_x$ for $t\le0$. Freely evolving simulations use
$h=2^{-7}$, with positions saved for analysis every $\delta t=2^{-4}$. Near zero velocity, the removable singularity in
Eq.~\eqref{eq:F_L} is handled by evaluating the local force through its Taylor expansion in $|\boldsymbol{v}_n|^2$.

\subsection{Full-Wave Model}\label{app:full_wave}

At time $t$, the history integral [Eq.~\eqref{eq:FW_nondim}] is split at the elapsed time $s=t$, separating waves
emitted along the computed trajectory \((0\leq s\leq t)\) from those emitted along the prescribed prehistory (\(s>t\)),
\begin{equation}\label{eq:app_FW_integral}
\begin{aligned}
  \vc{F}_W ={}& 2\int_{0}^{t}J_{1}(d(s))\,\vc{\hat{d}}(s)\,
                \mathrm{e}^{-(1-\Gamma)s}\ds\\
              &+2\int_{t}^{\infty}J_{1}(d(s))\,\vc{\hat{d}}(s)\,
                \mathrm{e}^{-(1-\Gamma)s}\ds .
\end{aligned}
\end{equation}
The first integral is evaluated on the grid $s=kh$ using composite Simpson quadrature; the second, along the prescribed rectilinear prehistory, uses adaptive Gauss--Kronrod quadrature with absolute and relative tolerances of $10^{-8}$. Both integrals are restricted to $s\leq s_{\max}=28/(1-\Gamma)$, where the exponential kernel has decayed to $\mathrm{e}^{-28}\approx10^{-12}$. Once $t\geq s_{\max}$, the prehistory contribution is omitted and the first integral
is truncated at $s_{\max}$.

\subsection{Jerking-Point Model}\label{app:jerking_point}

The jerking-point force in Eq.~\eqref{eq:F_JP} is evaluated at every time step from the stored trajectory over the same history window, $0\le s\le s_{\max}$, used for the full-wave integral. To suppress small-scale fluctuations in $d'(s)$, we apply a Gaussian-weighted moving average over an elapsed-time window of width \(\Delta s=2\pi/(25u_0)\), corresponding to a distance of one twenty-fifth of a wavelength traveled at the preferred speed \(u_0\). Every pair of consecutive extrema of the smoothed $d'(s)$ defines a jerking point, located by the integrated-error balance described in Sec.~\ref{sec:mechanism}. 

The representative directions $\vc{\hat{d}}_{Lj}$ and $\vc{\hat{d}}_{Rj}$ are obtained by averaging the displacement vector $\vc{d}(s)$ over an elapsed-time window of width \(\Delta s_A=\ell_A/u_0\) on either side of $s_j$, and normalizing the resulting vectors. We use \(\ell_A=2\pi(0.11+0.1\,\Gamma)\), corresponding to roughly an eighth to a fifth of a wavelength over the memory range, with coefficients chosen to best reproduce the full-model normal impulse in the prescribed-turn comparison  [Fig.~\ref{fig:main_Fig_4}] over \(0.2\leq\Gamma\leq0.8\). This corresponds to an elapsed-time interval \(\Delta s_A\) of approximately one dimensionless time unit. Note that the smoothing window described above is several times shorter than this averaging window.

In the freely evolving simulations, each averaging window is shortened to end at the neighboring jerking point, subject to a minimum equivalent spatial length of \(\ell_A/4\) (elapsed-time width \(\Delta s_A/4\)). If the neighboring point lies within this minimum window, the window extends beyond it. This minimum prevents excessively short windows, which underestimate the restoring force and persistence. 
For the prescribed turns of Fig.~\ref{fig:main_Fig_4}, 
the detection
algorithm identifies two closely spaced jerking points: one at the turn and a spurious
one on the pre-turn segment,  where  the trajectory geometry causes \(d'(s)\) to approach \(u_0\) gradually.
Stronger smoothing weakens the spurious contribution without eliminating it, but worsens the overall force approximation. Shortly after the turn, the two detected points are separated along the trajectory by less than \(\ell_A\), so truncating the averaging windows at the neighboring point would leave insufficient data to estimate the representative directions. We therefore retain the full window length \(\ell_A\) on both sides.

All jerking points within the history window, \(0\le s\le s_{\max}\), are retained in the sum of Eq.~\eqref{eq:F_JP}. For \(\kappa_0=1\) and \(0.2\leq\Gamma\leq0.8\), retaining only the most recent jerking point recovers at most \(14\,\%\) of the increase in persistence time relative to the local model; retaining the two most recent recovers at most \(31\,\%\). The full set reproduces the full-model persistence [Fig.~\ref{fig:main_Fig_5}(b)].

\vspace{0.5\baselineskip}
\noindent\textbf{Algorithm for computing \(\vc{F}_{JP}\):}
\begin{algorithmic}[1]
  \State Initialize \(\vc{F}_{JP}=\vc{0}\)
  \State Compute \(d(s)\) and \(d'(s)\) for \(0\le s\le s_{\max}\)
  \State Smooth \(d'(s)\)
  \State Locate the extrema \(s_i\), \(i=1,2,\ldots\), of the smoothed \(d'(s)\)
  \For{each pair of consecutive extrema \((s_{Lj},s_{Rj})=(s_i,s_{i+1})\)}
      \State Locate the jerking point \(s_j\) by the integrated-error balance
  \EndFor
  \For{each jerking point \(s_j\)}
      \State Construct the left and right averaging windows using the prescription above; average \(\vc{d}(s)\) within each window and normalize to obtain \(\vc{\hat{d}}_{Lj}\) and \(\vc{\hat{d}}_{Rj}\).
      \State Evaluate \(D_{Xj}\) and \(\theta_{Xj}\), \(X\in\{L,R\}\), from Eq.~\eqref{eqn:Dj_twosided}
      \State Add the \(j\)th term of Eq.~\eqref{eq:F_JP} to \(\vc{F}_{JP}\)
  \EndFor
  \State \Return \(\vc{F}_{JP}\)
\end{algorithmic}

\section{Spatial Damping}\label{app:spatial_damping}

To assess the effect of the far-field spatial damping neglected in Eq.~\eqref{eq:FW_nondim}, we perform additional simulations in which the wave generated by each impact is multiplied by the envelope \(\mathcal{E}(d)=1+(\mathrm{e}^{-d/\ell_0}-1)\,\mathrm{e}^{-1/d^2}\)~\cite{WangH2026}. Here, \(\ell_0\) is the dimensionless viscous damping length. In the  deep-fluid limit, it is given by
\begin{equation}\label{eq:app_l0}
  \ell_0=\frac{g+3\sigma_s k_F^2/\rho_f}{\omega}\sqrt{\frac{T_M}{2\nu_e}},
\end{equation}
where \(g\) is the gravitational acceleration, \(\sigma_s\) and \(\rho_f\) are the surface tension and density of the fluid, and \(\nu_e\) is the effective kinematic viscosity of \citet{Molacek2013}. The envelope approaches unity near the impact point and attenuates the waves at larger distances. The corresponding wave force is
\begin{equation}\label{eq:app_FW_damped}
  \vc{F}_W=2\int_{0}^{\infty}\bigl[J_{1}(d)\,\mathcal{E}(d)-J_{0}(d)\,\mathcal{E}'(d)\bigr]\,\vc{\hat{d}}(s)\,
  \mathrm{e}^{-(1-\Gamma)s}\ds ,
\end{equation}
which we integrate using the same numerical scheme, parameters, and number of trajectories as in the simulations without spatial damping. 

Including spatial damping further increases the full-model diffusivity by up to 34\,\% at low memory
(\(\Gamma\le0.2\)) and by at most 9\,\% at higher memory (\(\Gamma\ge0.4\)).
At low memory, the mean walking speed increases by up to 8\,\%, accompanied by an increase in  orientational persistence. These changes are consistent with the approximate relation \(\mathfrak{D}=\langle u^2\rangle\tau_p/2\) [Eq.~\eqref{eq:D_local} with \(\langle u^2\rangle\) in place of \(u_0^2\)], which agrees with the measured diffusivity to within 8\,\%, both with and without spatial damping.

\section{Normal Impulse After a Sharp Turn\label{app:turn_impulse}}

\begin{figure}[t]
  \centering
  \includegraphics[width=\columnwidth]{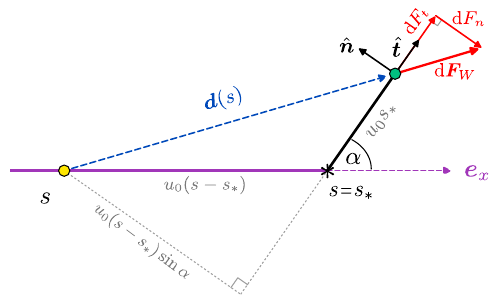}
  \caption{\textbf{Geometry of the  wave force after a sharp turn.} The walker (green marker) is shown a time $s_*$ after turning through angle $\alpha$ at the spatial origin (asterisk). The yellow dot marks a pre-turn position where a wave was emitted an elapsed time
  $s>s_*$ ago, a distance $u_0(s-s_*)$ before the turn. Its wave-force contribution $\dd\vc{F}_W$ (red) acts along the source-to-walker displacement $\vc{d}(s)$ (blue, dashed), with components  $\dd F_t$
   tangential to the post-turn path and  $\dd F_n$ along its normal $\vc{\hat{n}}$. The normal projection is determined by the source's perpendicular offset
  $u_0(s-s_*)\sin\alpha$ from the post-turn path. Post-turn sources
  $(s<s_*)$ lie on this path and exert no normal force. \label{fig:turn_geometry}}
\end{figure}

Here we compute the normal impulse of the full model for the prescribed constant-speed turn introduced in Sec.~\ref{sec:mechanism}.
We place the spatial origin  at the turn and denote the time elapsed since the turn by $s_*$, while \(s\) remains the elapsed time since wave emission [Fig.~\ref{fig:turn_geometry}]. 
The walker’s current position is \(u_0s_*\hat{\boldsymbol t}\), where $\vc{\hat{t}}=(\cos\alpha,\sin\alpha)$ is the post-turn unit direction.
 The normal force $F_n$ is the component of $\vc{F}_W$ along $\vc{\hat{n}}=(-\sin\alpha,\cos\alpha)$, the unit normal to the post-turn trajectory. Waves emitted after the turn, $s<s_*$, have 
$\vc{\hat{d}}(s)=\vc{\hat{t}}$, and therefore contribute no normal force. For pre-turn sources, $s>s_*$, the source position is \(-u_0(s-s_*)\boldsymbol e_x\), where $\vc{e}_x$ is the pre-turn unit direction. The displacement from the source to the walker and its normal projection are 
\begin{equation}\label{eq:app_d_turn}
\begin{aligned}
  \vc{d}(s)&=u_0s_*\,\vc{\hat{t}}+u_0(s-s_*)\,\vc{e}_x,\\
  \vc{\hat{n}}\cdot\vc{d}(s)&=-u_0(s-s_*)\sin\alpha.
\end{aligned}
\end{equation}

The walker, turn location, and pre-turn wave source form a triangle with path-segment lengths \(u_0s_*\) and \(u_0(s-s_*)\) and interior angle \(\pi-\alpha\) at the turn [Fig.~\ref{fig:turn_geometry}]. The source-to-walker distance is therefore $d(s)=u_0\rho$, where the law of cosines gives $\rho^2=s_*^2+(s-s_*)^2+2s_*(s-s_*)\cos\alpha$.
Equation~\eqref{eq:FW_nondim} then gives the wave-force contribution and its normal projection as
\begin{equation}\label{eq:app_dF}
\begin{aligned}
  \dd\vc{F}_W&=2J_1(u_0\rho)\,\vc{\hat{d}}(s)\,\mathrm{e}^{-(1-\Gamma)s}\ds ,\\
  \dd F_n&=-2\sin\alpha\,J_1(u_0\rho)\,\frac{s-s_*}{\rho}\,\mathrm{e}^{-(1-\Gamma)s}\ds .
\end{aligned}
\end{equation}
Integrating over all pre-turn sources gives
\begin{equation}\label{eq:app_Fn_turn}
  F_n(s_*)=-2\sin\alpha\int_{s_*}^{\infty}J_1(u_0\rho)\,\frac{s-s_*}{\rho}\,\mathrm{e}^{-(1-\Gamma)s}\ds .
\end{equation}

The normal impulse is then $I_n=\int_0^\infty F_n(s_*)\,\dd s_*$, giving a double integral over $0\leq s_*\leq s<\infty$. 
The key simplification is to recognize that the triangle in Fig.~\ref{fig:turn_geometry} has an overall size set by \(s\) and a shape set by the ratio \(s_*/s\). At fixed shape, \(\rho\) scales with \(s\), while the normal projection factor \((s-s_*)/\rho\) remains unchanged. This suggests integrating over  size and  shape  separately. We reverse the order of integration: the same domain is covered by taking \(s\) from zero to infinity and, for each fixed \(s\), taking \(s_*\) from zero to \(s\). We then introduce the shape variable $\zeta=s_*/s$, with $0\le\zeta\le1$, and integrate first over $s$ at fixed $\zeta$, and then over $\zeta$. 
Writing $\mathcal{K}(s,s_*)$ for the integrand of
Eq.~\eqref{eq:app_Fn_turn}, we obtain
\begin{equation}\label{eq:app_In_swap}
\begin{aligned}
  I_n&=\int_0^\infty\!\!\int_{s_*}^{\infty}\mathcal{K}\,\ds\,\dd s_*
      =\int_0^\infty\!\!\int_{0}^{s}\mathcal{K}\,\dd s_*\,\ds\\
     &=\int_0^1\!\!\int_0^\infty\mathcal{K}\,s\,\ds\,\dd\zeta ,
\end{aligned}
\end{equation}
since $\dd s_*=s\,\dd\zeta$ at fixed $s$. 

At fixed $\zeta$, the scale distance becomes $\rho=s\sqrt{1-4\zeta(1-\zeta)\sin^2(\alpha/2)}$,  proportional to $s$. Defining
$b(\zeta)=u_0\sqrt{1-4\zeta(1-\zeta)\sin^2(\alpha/2)}$,  we have \(u_0\rho=bs\)  and $(s-s_*)/\rho=u_0(1-\zeta)/b$. Substituting into Eq.~\eqref{eq:app_In_swap} separates the size and shape dependence:
\begin{equation}\label{eq:app_In_sep}
  I_n=-2u_0\sin\alpha\int_0^1\frac{1-\zeta}{b}\left[\int_0^\infty sJ_1(bs)\,\mathrm{e}^{-(1-\Gamma)s}\ds \right]\dd\zeta.
\end{equation}
The inner integral is a known Laplace transform, equal to $b/[(1-\Gamma)^2+b^2]^{3/2}$. Defining
$h(\zeta)=[(1-\Gamma)^2+b(\zeta)^2]^{-3/2}$, we obtain
\begin{equation}\label{eq:app_In_h}
  I_n=-2u_0\sin\alpha\int_0^1(1-\zeta)\,h(\zeta)\,\dd\zeta .
\end{equation}

To further simplify the calculation, we can now leverage symmetry. Since $b(\zeta)$, and hence $h(\zeta)$, depend on $\zeta$ only through the  $\zeta(1-\zeta)$, $h$ is symmetric about $\zeta=1/2$, i.e.\ $h(1-\zeta)=h(\zeta)$. Substituting $\zeta\to1-\zeta$ therefore gives
\begin{equation}\label{eq:app_In_sym}
\int_0^1(1-\zeta)h(\zeta),\dd\zeta
=\int_0^1\zeta h(\zeta),\dd\zeta
=\frac12\int_0^1h(\zeta),\dd\zeta.
\end{equation}
Using this identity in Eq.~\eqref{eq:app_In_h} yields
\begin{equation}\label{eq:app_In_zeta}
\begin{aligned}
  I_n=-u_0\sin\alpha\int_0^1 & \bigl[(1-\Gamma)^2+u_0^2\\
     &-4u_0^2\sin^2(\alpha/2)\,\zeta(1-\zeta)\bigr]^{-3/2}\dd\zeta .
\end{aligned}
\end{equation}

The remaining integral can be evaluated in closed form by setting \(y=\zeta-\tfrac12\), which rewrites the integrand as \((a+cy^2)^{-3/2}\), with \(a=(1-\Gamma)^2+u_0^2\cos^2(\alpha/2)\) and \(c=4u_0^2\sin^2(\alpha/2)\). This yields
\begin{equation}\label{eq:In_closed}
  I_n(\alpha)=-\frac{2u_0\sin\alpha}
      {\sqrt{(1-\Gamma)^2+u_0^2}\,\bigl[2(1-\Gamma)^2+u_0^2(1+\cos\alpha)\bigr]} .
\end{equation}
Direct numerical integration of the full-model force confirms Eq.~\eqref{eq:In_closed} to numerical accuracy over the parameter range examined.

For small angles, $I_n\simeq-u_0\alpha\,[(1-\Gamma)^2+u_0^2]^{-3/2}$, with \(\alpha\) measured in radians, explaining the linear growth of $|I_n|$ in
Fig.~\ref{fig:main_Fig_4}(d). At $\alpha=180^\circ$ the walker reverses direction along the same line, and $I_n=0$. Differentiating the angle-dependent factor $\sin\alpha/[2(1-\Gamma)^2+u_0^2(1+\cos\alpha)]$ shows that the impulse magnitude is maximal when
$[2(1-\Gamma)^2+u_0^2]\cos\alpha+u_0^2=0$. The maximizing turn angle \(\alpha_*\) and corresponding impulse magnitude are therefore
\begin{equation}\label{eq:alpha_star}
\begin{aligned}
  \cos\alpha_*&=-\frac{u_0^2}{2(1-\Gamma)^2+u_0^2},\\
  |I_n(\alpha_*)|&=\frac{u_0}{(1-\Gamma)\bigl[(1-\Gamma)^2+u_0^2\bigr]} .
\end{aligned}
\end{equation}
Since $\cos\alpha_*<0$, the maximum occurs at $\alpha_*>90^\circ$, with $\alpha_*\to180^\circ$
as $\Gamma\to1$. 

\section{Breakdown of the Added-Mass Approximation}\label{app:added_mass}

The local force \(\vc F_L\) is the leading term of the weak-acceleration expansion of \citet{Bush2014}. Writing \(\vc v=\dot{\vc x}_p\), \(v=|\vc v|\), and \(\eta=(1-\Gamma)^2+v^2\), the first acceleration-dependent correction gives
\begin{equation}\label{eq:am_FW}
\vc F_W\simeq\vc F_L
-\frac{\dot{\vc v}}{\eta^{3/2}}
+\frac{3(\vc v\cdot\dot{\vc v})\vc v}{\eta^{5/2}}.
\end{equation}
Substituting this approximation into the deterministic equation of motion [Eq.~\eqref{eq:strobe_nondim} with \(\varepsilon=0\)], collecting the acceleration terms on the left-hand side, and projecting along the velocity yields
\begin{equation}\label{eq:am_masses1}
m_t(v)\dot v=\hat{\vc t}\cdot\vc F_L-v,
\qquad
m_t(v)=\kappa_0+
\frac{(1-\Gamma)^2-2v^2}{[(1-\Gamma)^2+v^2]^{5/2}},
\end{equation}
where \(\hat{\vc t}=\vc v/v\). Projecting the same equation onto the unit normal gives the normal effective inertia \(m_n=\kappa_0+\eta^{-3/2}\), which remains positive throughout the parameter range studied. By contrast, the effective tangential inertia \(m_t\) crosses zero and becomes negative over a finite speed interval when
\begin{equation}\label{eq:am_band}
\kappa_0(1-\Gamma)^3<2(2/5)^{5/2}\simeq0.2024.
\end{equation}
The inequality is satisfied at the sampled memory values \(\Gamma=0.6\) and \(0.8\) for both \(\kappa_0=1\) and \(2.4\). In each case, the negative-inertia interval lies below the preferred walking speed $u_0$. At its boundaries, the effective tangential inertia vanishes, but the net tangential force does not. The predicted acceleration therefore diverges as the speed approaches either boundary, invalidating the weak-acceleration approximation. We therefore omit the added-mass correction from the local model.

\bibliography{refs,refs_KAN}

\end{document}